\documentclass{article}
\usepackage[margin=1in]{geometry}
\usepackage{graphicx}
\usepackage{amsmath,amssymb,amsthm}
\usepackage{bm}
\usepackage{tikz}
\usepackage{authblk}
\usepackage[backend=biber, style=ieee, sorting=none, doi=false, isbn=false]{biblatex}
\definecolor{linkblue}{rgb}{0.0,0.2,0.5}
\usepackage[colorlinks=true, allcolors=linkblue]{hyperref}

\newtheorem{theorem}{Theorem}
\newtheorem{lemma}{Lemma}
\newtheorem*{remark*}{Remark}

\newcommand{\iu}{\textrm{i}}
\newcommand{\du}{\textrm{d}}
\newcommand{\eu}{\textrm{e}}
\newcommand{\nc}{{\textrm{(nc)}}}
\newcommand{\half}{{\frac{1}{2}}}

\newcommand{\djp}{{D_\bj^+}}
\newcommand{\djm}{{D_\bj^-}}
\newcommand{\mjm}{{M_\bj^-}}

\newcommand{\bx}{{\bm{x}}}
\newcommand{\be}{{\bm{e}}}
\newcommand{\bi}{{\bm{i}}}
\newcommand{\bk}{{\bm{k}}}
\newcommand{\bj}{{\bm{j}}}
\newcommand{\bn}{{\bm{n}}}
\newcommand{\bp}{{\bm{p}}}
\newcommand{\bw}{{\bm{w}}}
\newcommand{\bO}{{\bm{O}}}
\newcommand{\setI}{{\mathcal{I}}}
\newcommand{\setR}{{\mathcal{R}}}
\newcommand{\sumj}{{\sum_{\bj\in\setR}}}
\newcommand{\q}{{q}}
\newcommand{\qc}{{\overline{q}}}
\newcommand{\mB}{\textbf{B}}
\newcommand{\mL}{\textbf{L}}
\newcommand{\mI}{\textbf{I}}
\newcommand{\mG}{\textbf{G}}
\newcommand{\mK}{\textbf{K}}
\newcommand{\mP}{\textbf{P}}
\newcommand{\mY}{\textbf{Y}}
\newcommand{\vu}{\textbf{u}}
\newcommand{\vg}{\textbf{g}}
\newcommand{\phimin}{\phi_\textrm{min}}
\newcommand{\phimax}{\phi_\textrm{max}}

\newcommand{\ozeta}{\overline{\zeta}}
\newcommand{\om}{\overline{m}}

\title{Stability at the free-space limit of FDTD schemes for the wave equation on arbitrary staircased domains}
\author{Jan Wouter Smits}
\affil{Eindhoven University of Technology}
\affil{\texttt{j.w.smits@tue.nl}}
\date{28 December 2026}

\begin{document}
\maketitle
\begin{abstract}
Finite-difference time-domain (FDTD) schemes are widely used to simulate room acoustics.
Their time step is limited by a stability condition, which in free space follows from von Neumann analysis.
For bounded domains such as rooms, stability up to the free-space limit has been proven only for a few schemes.
For the face-centered cubic scheme and the commonly used interpolated schemes, the proven limit is 18\% to 24\% lower, although simulations at the free-space limit show no sign of instability.
We prove that with one-sided boundary closures, any two-step (leapfrog) FDTD scheme with non-negative stencil coefficients that is stable in free space is also stable on a staircased domain of arbitrary shape.
The result holds for rigid walls and for passive, frequency-dependent impedance walls integrated with the trapezoidal rule.
The proof embeds the domain in a periodic one and uses standard eigenvalue inequalities for symmetric matrices.
The free-space limit can thus be used for any geometry, without computing eigenvalues.
Numerical examples illustrate stability at the free-space limit, and show that it can be lost with centered closures or with negative coefficients.
\end{abstract}

\section{Introduction}

Finite-difference time-domain (FDTD) methods were first applied to room acoustics in the early nineties~\cite{chiba1993analysis,botteldooren1994acoustical,savi94} and have remained popular since, thanks to their simplicity and efficiency. Early methods were based on the original staggered Yee grid~\cite{yee1966numerical} and its equivalent second-order formulation, known as the standard leapfrog (SLF) scheme~\cite{Strikwerda}. Later refinements improved accuracy and/or efficiency by using compact interpolated finite-difference stencils~\cite{bilbao2004book, kowalczyk2010room}, stencils defined over sub-grids such as the face-centered cubic (FCC) scheme~\cite{hamilton2013finitedifference} and wider stencils with high-order formal accuracy~\cite{vanMourik,bilbao2018higherorder}. Implicit methods have also been proposed as a way to increase accuracy~\cite{hamilton2014revisiting, smits2025optimised}.

In room acoustics, boundaries typically have complex geometry and frequency-dependent impedance. The uniform grid of FDTD methods leads to a staircase approximation of the boundary geometry. The resulting positional errors can be reduced through grid refinement. Staircasing also biases the wall area, which causes absorption errors that do not reduce with refinement~\cite{bilbao2013modeling} but can be offset by compensating the input boundary impedances~\cite{hamilton2021pffdtd, smits2024compensation}.
The staircase boundary closures used are commonly one of two kinds: \emph{one-sided} closures~\cite{Botteldooren95,webb2011computing}, also known as \emph{velocity-centered} closures~\cite{botts2014spectral}, discretize the boundary gradient with a single-step difference across the boundary, whereas \emph{pressure-centered}  closures, here called \emph{centered}, use gradient operators that are symmetric around the boundary nodes~\cite{kowalczyk2008formulation,kowalczyk2010room}. The centered closures offer formal second-order accuracy, but the resulting schemes are unstable for a variety of non-cuboid geometries~\cite{borreljensen2012realtime,botts2014spectral,hamilton2014finitevolume}. No simple rules have been found to predict when such instabilities occur, which limits the practical application of centered closures.

One-sided closures, on the other hand, have been proven stable for the nearest-neighbor FDTD schemes with passive boundaries irrespective of geometry. Using a discrete energy analysis, Bilbao~\cite{bilbao2013modeling} showed that the SLF scheme in two and three dimensions is stable up to the free-space (von Neumann) limit. 
He also noted that the analysis gives a sufficient rather than tight condition, and found a time-step bound below the free-space limit for the 2-D scheme on hexagonal grids. Hamilton~\cite{hamilton2014finitevolume} also found a reduced bound for the 3-D FCC scheme, $\sqrt{2/3}$ times the free-space limit~\cite{bilbao2015finite, hamilton2016phd}. More recently, the energy analysis was extended to compact interpolated schemes with non-negative coefficients, again with a bound that is in general below the free-space limit~\cite{smits2025optimised}. A Courant number below the free-space limit increases the dispersion error of most of these schemes and reduces their usable bandwidth~\cite{bilbao2012optimized,kowalczyk2010room,hamilton2016phd}.
FCC simulations have nevertheless been run at the free-space limit without signs of instability~\cite{hamilton2013room,hamilton2016phd,smits2025optimised}. Bilbao and Hamilton~\cite{bilbao2018passive} showed through a system matrix analysis that finite-volume (FV) systems that are stable for Neumann boundary conditions remain stable when passive frequency-dependent boundary conditions are substituted and this implies that the same holds for the standard nearest-neighbor FDTD schemes. Within this FV framework, the stable time step still has to be found for each geometry by numerically evaluating the maximum eigenvalue of the discrete Laplacian.

In this article, we prove stability up to the free-space limit, independent of geometry, for the family of two-step (leapfrog) schemes with non-negative stencil coefficients and one-sided boundary closures. 
This family includes the standard nearest-neighbor schemes and the compact interpolated schemes tabulated by Kowalczyk and van Walstijn~\cite{kowalczyk2010room}, and so closes the gap noted above between the proven and the free-space limits.
Operators of formal high order are excluded by the non-negativity constraint.
The eigenvalues of the discrete Laplacian with Neumann closure are shown to lie within the range allowed by the free-space stability condition, so that there is no need to reduce the time step when Neumann boundaries are introduced, or to evaluate the eigenvalues for each geometry. 
The proof embeds the bounded domain in a periodic one, to which the von Neumann condition applies, and uses standard eigenvalue interlacing relations~\cite{brouwer2012spectraofgraphs}.
Extending the analysis of Bilbao and Hamilton~\cite{bilbao2018passive} to the schemes considered here gives the same limit for impedance boundaries of any passive admittance, including frequency-dependent boundaries integrated with the trapezoidal rule. Together, these results justify the existing practice of running the FCC and other non-negative coefficient schemes at the free-space limit.

\section{Continuous model equations\label{sec:model-system}}
\subsection{Wave equation and boundary conditions}
The $d$-dimensional homogeneous wave equation for a scalar quantity $u(\bx,t)$, at position $\bx\in\mathbb{R}^d$ and time $t\in\mathbb{R}^+$, is given for an open volumetric domain $\Omega\subset\mathbb{R}^d$ by 
\begin{equation}
\label{eq:wave}
    \partial_{tt} u(\bx, t) = c_0^2\Delta u(\bx, t), \quad\bx\in\Omega, t\in[0,\infty),
\end{equation}
where $c_0$ is the wave propagation speed, assumed constant over the domain. 
In acoustics, $u$ may represent either acoustic pressure or a scalar velocity potential. 

Equation \eqref{eq:wave} is combined with frequency-dependent impedance boundary conditions of the form
\begin{equation}
\label{eq:bc}
    \bn(\bx)\cdot\nabla u(\bx, t) = -c_0^{-1}\int_0^t y(\bx, t-\tau)\partial_\tau u(\bx,\tau)\du \tau, \quad\bx\in\partial\Omega, t\in[0,\infty),
\end{equation}
where $\partial\Omega$ is the boundary of $\Omega$, $\bn(\bx)$ is the outward unit normal vector and $y(\bx, t)$ is the normalized admittance impulse response at position $\bx\in\partial\Omega$, which is causal and time-invariant. The boundary is assumed to be piecewise smooth, so that the normal is defined almost everywhere.

The normalized admittance $y$ in \eqref{eq:bc} corresponds to the product of the acoustic boundary admittance and the characteristic impedance of the medium. Simplified boundary conditions arise when the boundaries are frequency-independent, giving local-in-time impedance (dynamic Robin) boundary conditions, $\bn\cdot\nabla u = -(y/c_0)\partial_t u$, or when the boundary admittance is zero, resulting in homogeneous Neumann or \emph{rigid} boundary conditions, $\bn\cdot\nabla u = 0$.

\subsection{Rational boundary admittance}
When boundaries are frequency-dependent, as is common in acoustics, the convolution in \eqref{eq:bc} is expensive to evaluate directly. It can be avoided when the admittance is a rational function of frequency, because \eqref{eq:bc} can then be replaced by a system of first-order local-in-time differential equations.
The Laplace transform $\hat{y}(s)$ of the admittance impulse response $y$, with $s=\sigma+\iu\omega$ and angular frequency $\omega$, is assumed to be rational with simple poles and to remain bounded as $|s|\rightarrow\infty$, so that it can be expressed as the partial fraction expansion
\begin{equation}
\label{eq:pfe}
    \hat{y}(s) = \gamma_\infty + \sum_{p=1}^{N_P}\frac{r_p}{s - \eta_p},
\end{equation}
with a real constant $\gamma_\infty$, $N_P$ poles $\eta_p\in\mathbb{C}$ and nonzero residues $r_p\in\mathbb{C}$, which are either real or occur in complex-conjugate pairs. The boundary conditions \eqref{eq:bc} can then be reformulated via a modal state-space model\cite{williams2007linear}, as
\begin{equation}
\label{eq:bc-ade}
\bn(\bx)\cdot\nabla u(\bx,t) = - \frac{\gamma_\infty}{c_0} \partial_t u(\bx,t)
- c_0^{-1}\sum_{p=1}^{N_P} r_p\partial_t\psi_p(\bx,t),
\end{equation}
where the auxiliary variables $\psi_p$ are defined by the $N_P$ first-order ordinary differential equations
\begin{equation}
\label{eq:aux}
\frac{\du\psi_p(\bx,t)}{\du t} - \eta_p\psi_p(\bx,t) = u(\bx, t),
\quad p=1,\ldots,N_P.
\end{equation}
The two formulations are equivalent when the field and the auxiliary variables are initially zero at the boundary, $u(\bx,0)=0$ and $\psi_p(\bx,0)=0$ for $\bx\in\partial\Omega$, which is assumed here.
This approach is known as the method of auxiliary differential equations (ADE)\cite{dragna2015generalized} and has become standard in numerical room acoustics.

We require the boundary to be \emph{passive}, meaning that it does not supply energy to the acoustic field\cite{triverio2007stability}. For an admittance of the form \eqref{eq:pfe}, this corresponds to $\hat{y}(s)$ being \emph{positive real}, i.e., analytic with non-negative real part for $\Re(s)>0$; equivalent conditions that are easier to verify are given in \cite{kim1971modern}.
A positive-real admittance has no poles in the open right half-plane, so that $\Re(\eta_p)\leq0$ and $y$ remains bounded as $t\rightarrow\infty$.

\section{Numerical scheme in free space\label{sec:free-space}}
The wave equation \eqref{eq:wave} is first discretized on an unbounded grid without boundary conditions. The solution is approximated by a grid function $u_\bi^n\approx u(\bi X, nT)$, with spatial step $X$, time step $T$, node index $\bi\in\setI\subseteq\mathbb{Z}^d$ and time index $n\in\mathbb{N}$. In this section, $\setI=\mathbb{Z}^d$; bounded domains are introduced in Section \ref{sec:boundary-closures}. From here on, $u$ refers to the grid function and not to the exact solution.

\subsection{Discrete wave equation}
The wave equation \eqref{eq:wave} is discretized with finite differences as
\begin{equation}
\label{eq:scheme}
D_{tt}u^n_\bi = c_0^2 D_\Delta u_\bi^n, \quad \bi\in\setI,
\end{equation}
where $D_\Delta$ is a finite-difference approximation to the Laplacian operator and $D_{tt}u_\bi^n=(u_\bi^{n+1} - 2u_\bi^n + u_\bi^{n-1})/T^2$ is the basic second-order time-difference operator.
With the spatial shift operators $E_\bj^\pm u_\bi = u_{\bi\pm\bj}$, the first-order difference operators in time and space are defined as
\begin{equation}
\label{eq:first-order-operators}
    D_t^\pm u_\bi^n = \frac{\pm(u_\bi^{n\pm 1} - u_\bi^n)}{T}, \quad
    D_\bj^\pm = \frac{\pm(E_\bj^\pm - 1)}{X\|\bj\|},
\end{equation}
for $\bj\in\mathbb{Z}^d\setminus\mathbf{0}$.
The discrete Laplacian can then be constructed as a weighted sum of these first-order operators:
\begin{equation}
\label{eq:stencil}
D_\Delta =\frac{2}{X}\sumj \frac{a_\bj\djp}{\|\bj\|},
\quad a_\bj = a_{-\bj},
\end{equation}
where the finite set $\setR\subset\mathbb{Z}^d\setminus\mathbf{0}$ contains the relative positions of the stencil nodes. The stencil is symmetric, so that $\setR$ contains $-\bj$ together with each $\bj$.
Consistency with the Laplacian requires that $\sumj a_\bj j_\mu j_\nu/\|\bj\|^2=\delta_{\mu\nu}$ for $\mu,\nu=1,\ldots,d$. Because the wave equation is invariant under signed permutations of the Cartesian axes, the coefficients are usually chosen to share this symmetry, in which case this condition reduces to $\sumj a_\bj=d$.

The stability results of this article apply to operators with non-negative coefficients, $a_\bj\geq 0$ for all $\bj\in\setR$. This class includes all schemes with equal coefficients, such as the standard leapfrog (SLF), cubic close-packed (CCP) and octahedral (OCTA) schemes\cite{bilbao2004book} and their face-centered and body-centered cubic variants\cite{hamilton2013finitedifference}, as well as the compact interpolated schemes of \cite{bilbao2004book} and \cite{kowalczyk2010room} for those parameter values that give non-negative coefficients.

In terms of the shift operators, \eqref{eq:stencil} becomes
\begin{equation}
\label{eq:link-weights}
    D_\Delta = \frac{1}{X^2}\sumj w_\bj\left(E_\bj^+ - 1\right),
    \quad w_\bj := \frac{2a_\bj}{\|\bj\|^2},
    \quad w_\bj = w_{-\bj}.
\end{equation}
The operator thus couples each node $\bi$ to the nodes $\bi+\bj$, $\bj\in\setR$. We will refer to such a pair of nodes as the \emph{link} $(\bi,\bj)$, and to $w_\bj$ as its \emph{link weight}.

\subsection{Von Neumann analysis}
The stability of scheme \eqref{eq:scheme} in free space can be investigated through von Neumann analysis\cite{Strikwerda}, with the plane-wave ansatz
\begin{equation}
\label{eq:ansatz}
u_\bi^n = \eu^{s n} \eu^{\iu \bk_X\cdot\bi}.
\end{equation}
In the remainder of this article, $s=\sigma_T+\iu\omega_T$ denotes the dimensionless complex Laplace variable, with $\sigma_T=\sigma T$ and $\omega_T=\omega T\in[-\pi,\pi]$,
and $\bk_X=\bk X$ is a dimensionless wave vector with $\bk_X\in[-\pi,\pi]^d$. The scheme is called stable when no such solution exists with $\sigma_T>0$ for any $\bk_X$, that is, when no plane wave grows exponentially in time. As is usual for second-order equations\cite{Strikwerda}, solutions that grow linearly with $n$ are admitted.

Substituting the ansatz \eqref{eq:ansatz} in \eqref{eq:scheme} results in the characteristic equation
\begin{equation}
\label{eq:characteristic}
    4\sinh^2(s/2) - \lambda^2 L(\bk_X) = 0,
\end{equation}
where $\lambda:=c_0T/X$ is the Courant number and $L$ is the real-valued gain of the discrete Laplace operator, found as
\begin{equation}
\label{eq:L-general}
    L(\bk_X) = 2\sumj  \frac{a_\bj}{\|\bj\|^2}\left(\cos(\bk_X\cdot\bj)-1\right)
    = \sumj w_\bj\left(\cos(\bk_X\cdot\bj)-1\right).
\end{equation}
The roots of \eqref{eq:characteristic} satisfy $\sigma_T\leq0$ for all $\bk_X$, so that the scheme is stable in free space, if and only if
\begin{equation}
\label{eq:gain-bounds}
    -\frac{4}{\lambda^2}\leq L(\bk_X)\leq 0, \quad \forall\,\bk_X\in[-\pi,\pi]^d.
\end{equation}
The upper bound holds automatically when all $a_\bj\geq0$. The lower bound determines the maximum stable Courant number, $\lambda_\textrm{max}=2/\sqrt{-\min_{\bk_X}L(\bk_X)}$,
which reproduces the well-known Courant-Friedrichs-Lewy (CFL) limit for leapfrog discretizations of the wave equation\cite{RichtmyerMorton1967, Taflove2005, Strikwerda}.
For compact stencils ($j_\nu\in\{-1,0,1\}$) whose coefficients are invariant under signed permutations of the Cartesian axes, the minimum of $L$ is attained with each component of $\bk_X$ equal to 0 or $\pi$\cite{smits2025optimised}. In three dimensions, permutation symmetry reduces the eight combinations to four cases, depending on how many components equal $\pi$.
\begin{remark*}
The definitions above assume a Cartesian grid, but the analysis that follows uses the stencil only through the link weights $w_\bj\geq0$. It therefore applies equally to a lattice with nodes at $X\mG\bi$, where $\mG$ is a non-singular $d\times d$ matrix, if $\bj$ is replaced by $\mG\bj$ in the link lengths $\|\bj\|$, in the consistency condition and in the normal projections of Section \ref{sec:boundary-closures}, and if $\bk_X$ is defined by $\bk_X\cdot\bi=X\bk\cdot\mG\bi$. As an example, the 2-D hexagonal scheme is obtained with the lattice vectors $(1,0)$ and $(1/2,\sqrt{3}/2)$ as the columns of $\mG$, $\setR=\{\pm(1,0),\pm(0,1),\pm(1,-1)\}$ and $a_\bj=1/3$, which gives $w_\bj=2/3$ and $\lambda_\textrm{max}=\sqrt{2/3}$.
\end{remark*}

\subsection{Periodic boundary conditions}
\label{sec:periodic}
Consider the cubic domain $\setI_P=\{\bi\in\mathbb{Z}^d\,|\,O_\nu\leq i_\nu<O_\nu+M,\ \nu=1,\ldots,d\}$, with its minimum vertex at $\bO=(O_1,\ldots,O_d)$ and $M$ nodes along each axis, and let the scheme \eqref{eq:scheme} be applied on $\setI_P$ with the periodic boundary conditions $u_{\bi+M\be_\nu}^n=u_\bi^n$, where $\be_\nu$ is the unit vector along axis $\nu$.
The plane waves \eqref{eq:ansatz} satisfy these conditions if and only if $k_{X,\nu}=2\pi m_\nu/M$ with $m_\nu\in\mathbb{Z}$.

Let $\mL_P$ denote the matrix representation of $X^2D_\Delta$ on $\setI_P$ with periodic boundary conditions. Because $w_\bj=w_{-\bj}$, this matrix is real symmetric. The $M^d$ plane waves with $m_\nu\in\{0,\ldots,M-1\}$ are linearly independent eigenvectors of $\mL_P$, and the corresponding eigenvalues are the values of the gain $L(\bk_X)$ of \eqref{eq:L-general}, which is $2\pi$-periodic in each component of $\bk_X$. Free-space stability \eqref{eq:gain-bounds} therefore implies that all eigenvalues of $\mL_P$ lie in the interval $[-4/\lambda^2,0]$.

\section{Boundary closures\label{sec:boundary-closures}}
We consider staircased boundaries, where the boundary condition is imposed on each link of the regular grid that is cut by the boundary. Formulations in which the grid or its cells conform to the boundary, such as fitted finite-volume cells\cite{bilbao2013modeling} and summation-by-parts operators with simultaneous approximation terms\cite{svard2013review}, are not considered here.

\subsection{Staircased geometry and Neumann closure}
\label{sec:geometry}
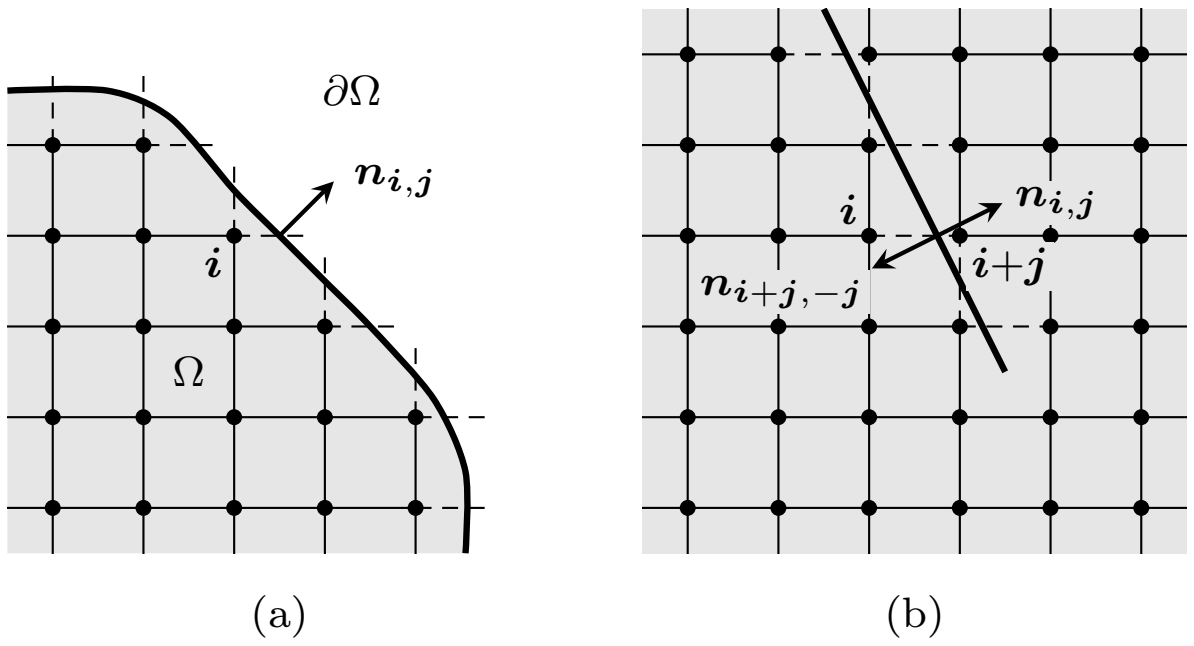
\begin{figure}
    \centering
    \begin{tikzpicture}[x=0.6cm,y=0.6cm,>=stealth,font=\footnotesize,
        lbl/.style={fill=black!10,inner sep=1pt},
        declare function={
            ina(\x,\y)=(\x+max(\y,1)<5.5)*(\y<4.5);
            sdb(\x,\y)=(\x+0.5*\y>4.25);}]
    \begin{scope}
        \clip (-0.5,-0.5) rectangle (5.5,5.5);
        \fill[black!10] plot[smooth] coordinates {(-0.5,4.6) (0.6,4.6) (1.3,4.3)
            (2,3.5) (2.5,3) (3,2.5) (3.5,2) (4.2,1.2) (4.55,0.4) (4.55,-0.5)}
            -- (-0.5,-0.5) -- cycle;
        \foreach \x in {-1,...,5} \foreach \y in {-1,...,5} {
            \pgfmathtruncatemacro{\nh}{ina(\x,\y)+ina(\x+1,\y)}
            \pgfmathtruncatemacro{\nv}{ina(\x,\y)+ina(\x,\y+1)}
            \pgfmathtruncatemacro{\nc}{ina(\x,\y)}
            \ifnum\nh=2 \draw (\x,\y)--(\x+1,\y);\fi
            \ifnum\nv=2 \draw (\x,\y)--(\x,\y+1);\fi
            \ifnum\nh=1 \ifnum\nc=1 \draw[densely dashed] (\x,\y)--(\x+0.8,\y);
                \else \draw[densely dashed] (\x+1,\y)--(\x+0.2,\y);\fi\fi
            \ifnum\nv=1 \ifnum\nc=1 \draw[densely dashed] (\x,\y)--(\x,\y+0.8);
                \else \draw[densely dashed] (\x,\y+1)--(\x,\y+0.2);\fi\fi
        }
        \draw[very thick] plot[smooth] coordinates {(-0.5,4.6) (0.6,4.6) (1.3,4.3)
            (2,3.5) (2.5,3) (3,2.5) (3.5,2) (4.2,1.2) (4.55,0.4) (4.55,-0.5)};
        \foreach \x in {0,...,5} \foreach \y in {0,...,5} {
            \pgfmathtruncatemacro{\nc}{ina(\x,\y)}
            \ifnum\nc=1 \fill (\x,\y) circle [radius=1.5pt];\fi
        }
    \end{scope}
    \draw[->,thick] (2.5,3) -- ++(0.6,0.6) node[right=0pt] {$\bn_{\bi,\bj}$};
    \node[lbl,below left=1pt] at (2,3) {$\bi$};
    \node[lbl] at (1.5,1.5) {$\Omega$};
    \node at (3.3,4.6) {$\partial\Omega$};
    \node at (2.5,-1.2) {(a)};
    \begin{scope}[xshift=4.2cm]
        \begin{scope}
        \clip (-0.5,-0.5) rectangle (5.5,5.5);
        \fill[black!10] (-0.5,-0.5) rectangle (5.5,5.5);
        \foreach \x in {-1,...,5} \foreach \y in {-1,...,5} {
            \pgfmathtruncatemacro{\nh}{(\y>1.5)*abs(sdb(\x,\y)-sdb(\x+1,\y))}
            \pgfmathtruncatemacro{\nv}{(\y>1.5)*abs(sdb(\x,\y)-sdb(\x,\y+1))}
            \ifnum\nh=0 \draw (\x,\y)--(\x+1,\y);\else \draw[densely dashed] (\x,\y)--(\x+1,\y);\fi
            \ifnum\nv=0 \draw (\x,\y)--(\x,\y+1);\else \draw[densely dashed] (\x,\y)--(\x,\y+1);\fi
        }
        \draw[very thick] (1.5,5.5) -- (3.5,1.5);
        \foreach \x in {0,...,5} \foreach \y in {0,...,5}
            \fill (\x,\y) circle [radius=1.5pt];
        \end{scope}
        \draw[->,thick] (2.75,3) -- ++(0.72,0.36) node[lbl,right=1pt] {$\bn_{\bi,\bj}$};
        \draw[->,thick] (2.75,3) -- ++(-0.72,-0.36) node[lbl,below left=0pt] {$\bn_{\bi+\bj,-\bj}$};
        \node[lbl,above left=1pt] at (2,3) {$\bi$};
        \node[lbl,below right=1pt] at (3,3) {$\bi{+}\bj$};
        \node at (2.5,-1.2) {(b)};
    \end{scope}
    \end{tikzpicture}
    \caption{Staircased representation of (a) the boundary $\partial\Omega$ of the domain and (b) an internal boundary, shown for the five-point stencil. Circles are the nodes of the domain $\setI$, solid lines are open links ($\q_{\bi,\bj}=1$) and dashed lines are blocked links ($\q_{\bi,\bj}=0$). Each blocked link $(\bi,\bj)$ has its own normal $\bn_{\bi,\bj}$, oriented away from node $\bi$.}
    \label{fig:boundaries}
\end{figure}

The geometry is represented by an adjacency indicator function $\q_{\bi,\bj}$, with $\bi\in\setI$ and $\bj\in\setR$, that equals 0 when the nodes $\bi$ and $\bi+\bj$ are separated by a boundary, and 1 otherwise. The link $(\bi,\bj)$ is then called \emph{blocked} or \emph{open}, respectively, and the complementary indicator is $\qc_{\bi,\bj}:= 1 - \q_{\bi,\bj}$. In this way, arbitrary geometry is represented to within the resolution of the grid, as illustrated in Fig. \ref{fig:boundaries}.

The indicator is assumed to satisfy, for all $\bi\in\setI$ and $\bj\in\setR$,
\begin{equation}
\label{eq:indicator-assumptions}
    \q_{\bi,\bj}=0 \;\;\textrm{when } \bi+\bj\notin\setI,
    \qquad
    \q_{\bi,\bj}=\q_{\bi+\bj,-\bj} \;\;\textrm{when } \bi+\bj\in\setI.
\end{equation}
Both conditions hold for any indicator derived from a physical boundary surface.
A boundary that separates two nodes of the domain, so that $\q_{\bi,\bj}=0$ with $\bi,\bi+\bj\in\setI$, will be called an \emph{internal boundary}; it represents a thin partition inside the domain (Fig. \ref{fig:boundaries}b).

For a blocked link, the shifted value in \eqref{eq:first-order-operators} is replaced by a \emph{ghost value}: $E_\bj^+u_\bi^n=u_{\bi+\bj}^n$ when $\q_{\bi,\bj}=1$, and $E_\bj^+u_\bi^n=\tilde{u}_{\bi,\bj}^n$ when $\q_{\bi,\bj}=0$. 
The ghost value $\tilde{u}_{\bi,\bj}^n$ belongs to the link $(\bi,\bj)$ and not to the grid position $\bi+\bj$, so that different links can have different ghost values at the same position. The ghost values are eliminated by applying the boundary conditions.

Since $\q_{\bi,\bj} + \qc_{\bi,\bj}=1$, the discrete Laplace operator of \eqref{eq:stencil} can now be separated into an internal and a boundary part as $D_\Delta=D_N+D_B$, where
\begin{align}
\label{eq:neumann-laplacian}
    D_N &= \frac{2}{X}
    \sumj \frac{a_\bj\q_{\bi,\bj}D_\bj^+}{\|\bj\|} \\
    \label{eq:boundary-laplacian}
    D_B &= \frac{2}{X}
    \sumj \frac{a_\bj\qc_{\bi,\bj}D_\bj^+}{\|\bj\|} .
\end{align}
The operator $D_B$ will be referred to as the \emph{boundary operator}. Under one-sided homogeneous Neumann boundary conditions, where the discrete gradient of the grid function across the boundary is set to zero,
\begin{equation}
\label{eq:one-sided-neumann}
D_\bj^+u_\bi^n
 = 0,
\quad \textrm{when }\qc_{\bi,\bj} = 1,
\end{equation}
the boundary operator vanishes, resulting in $D_\Delta=D_N$. The operator $D_N$ is therefore referred to as a (discrete) \emph{Neumann Laplacian}.
Under one-sided homogeneous Dirichlet conditions, the ghost values are instead set to zero, $\tilde{u}_{\bi,\bj}^n=0$ when $\qc_{\bi,\bj}=1$.

\subsection{One-sided impedance boundary conditions}
\label{sec:one-sided-impedance}
For a blocked link $(\bi,\bj)$ that crosses a boundary with normalized admittance $Y_{\bi,\bj}$, the one-sided (staircased) impedance boundary condition is formulated, following~\cite{smits2025optimised}, as
\begin{equation}
\label{eq:impedance-boundary-condition}
 -D_\bj^+ u_\bi^n
 = \frac{A_{\bi,\bj}Y_{\bi,\bj}}{c_0}M_t^-D_t^+u_\bi^n, \quad
 A_{\bi,\bj} = \frac{\bn_{\bi,\bj}\cdot\bj}{\|\bj\|},
 \quad \textrm{when }\qc_{\bi,\bj}=1,
\end{equation}
where $M_t^\pm u^n=\half(u^{n\pm1}+u^n)$ are the first-order averaging operators in time, so that $M_t^-D_t^+$ is the centered time difference. The unit normal $\bn_{\bi,\bj}$ is taken at the point where the link first crosses the boundary, seen from node $\bi$, and it is oriented away from that node (Fig. \ref{fig:boundaries}), so that $0\leq A_{\bi,\bj}\leq1$. An internal boundary may carry a different admittance on each of its sides.
With the factor $A_{\bi,\bj}$, a link that is oblique to the boundary contributes only through its component normal to the boundary. The tangential component is excluded deliberately, because it corresponds to the excess boundary area of the staircased representation and would bias the absorption\cite{smits2024compensation}.
The stability analysis uses only that $A_{\bi,\bj}\geq0$.

Substituting \eqref{eq:impedance-boundary-condition} in \eqref{eq:boundary-laplacian} gives the boundary operator
\begin{equation}
\label{eq:robin-boundary-operator}
    D_B^{(I)} =
    -\frac{2\beta_\bi\overline{Y}_\bi}{c_0 X}
    (M_t^-D_t^+),
\end{equation}
which is centered in time and local in space. Here, for a boundary node $\bi$, i.e., a node with at least one blocked link of nonzero weight, $\beta_\bi$ is a geometry-dependent constant, which is positive for non-negative coefficients, and $\overline{Y}_\bi$ is a weighted average of the compensated admittances $A_{\bi,\bj}Y_{\bi,\bj}$, given by
\begin{align}
    \beta_\bi &= \sumj\frac{a_\bj\qc_{\bi,\bj}}{\|\bj\|}, \nonumber\\
\label{eq:overline-Y}
    \overline{Y}_{\bi} &= \frac{1}{\beta_\bi}
    \sumj \frac{a_\bj \qc_{\bi,\bj}
    Y_{\bi,\bj}(\bn_{\bi,\bj}\cdot\bj)}{\|\bj\|^2}.
\end{align}
Whenever $\beta_\bi=0$, the sum in \eqref{eq:overline-Y} is used directly for the product $\beta_\bi\overline{Y}_\bi$ in \eqref{eq:robin-boundary-operator}.

The Neumann condition \eqref{eq:one-sided-neumann} places a rigid wall at the midpoint of the link, as in staggered-grid formulations with the wall at the velocity nodes\cite{Botteldooren95}. For the SLF stencil with $A_{\bi,\bj}=1$, the impedance condition \eqref{eq:impedance-boundary-condition} is the ``velocity-centered'' condition of \cite{webb2011computing,botts2014spectral,oxnard2018investigating}, and it coincides with a finite-volume boundary update with full cells at the boundary\cite{hamilton2014finitevolume}.

\subsection{Frequency-dependent impedance boundary conditions}
\label{sec:frequency-dependent-boundaries}
The impedance condition \eqref{eq:impedance-boundary-condition} is stated for real, frequency-independent admittances $Y_{\bi,\bj}$. For the rational admittances \eqref{eq:pfe}, the boundary relation \eqref{eq:bc-ade} is discretized in the same manner\cite{smits2026lounge}, giving
\begin{equation}
\label{eq:fd-impedance-boundary-condition}
 -D_\bj^+ u_\bi^n
 = \frac{A_{\bi,\bj}}{c_0}M_t^-D_t^+\Big(\gamma_\infty u_\bi^n + \sum_{p=1}^{N_P}r_p\psi_p^n\Big),
 \quad \textrm{when }\qc_{\bi,\bj}=1,
\end{equation}
where $\gamma_\infty$, $r_p$ and $\eta_p$ are the admittance parameters of the boundary crossed by the link $(\bi,\bj)$, and $\psi_p^n$ are auxiliary grid functions that are stored at the boundary node $\bi$ for each boundary material adjacent to it. The corresponding indices are omitted for brevity.
The auxiliary equations \eqref{eq:aux} are discretized with the trapezoidal rule\cite{bilbao2018passive}, as
\begin{equation}
\label{eq:aux-discrete}
    D_t^+\psi_p^n - \eta_p M_t^+\psi_p^n = M_t^+u_\bi^n, \quad p=1,\ldots,N_P.
\end{equation}
At each boundary node, \eqref{eq:scheme}, \eqref{eq:fd-impedance-boundary-condition} and \eqref{eq:aux-discrete} can be solved in closed form for $u_\bi^{n+1}$ and $\psi_p^{n+1}$, so that the scheme remains explicit.

For grid functions with the time dependence $\eu^{sn}$ of \eqref{eq:ansatz}, where $s=\sigma_T+\iu\omega_T$ and $\eu^s\neq-1$, the auxiliary equations \eqref{eq:aux-discrete} become
\begin{equation}
\label{eq:aux-transfer}
    \left(\frac{\zeta_\circ(s)}{T}-\eta_p\right)\psi_p^n = u_\bi^n,
    \quad
    \zeta_\circ(s) := 2\tanh(s/2) = \frac{2(\eu^s-1)}{\eu^s+1},
\end{equation}
where $\zeta_\circ$ is known as the bilinear (s-)operator or bilinear transform. Its real part, $\Re(\zeta_\circ(s))=2\sinh(\sigma_T)/(\cosh(\sigma_T)+\cos(\omega_T))$,
is strictly positive for $\sigma_T>0$. Because the poles satisfy $\Re(\eta_p)\leq0$, the factor on the left-hand side of \eqref{eq:aux-transfer} then cannot vanish, and the auxiliary variables are uniquely determined by $u_\bi^n$. Substituting them in \eqref{eq:fd-impedance-boundary-condition} shows that the frequency-dependent condition takes the form of \eqref{eq:impedance-boundary-condition}, with the constant $Y_{\bi,\bj}$ replaced by the transfer function
\begin{equation}
\label{eq:Y-discrete}
    Y_{\bi,\bj}(s) = \gamma_\infty + \sum_{p=1}^{N_P}\frac{r_p}{\zeta_\circ(s)/T-\eta_p},
\end{equation}
that is, by the continuous admittance \eqref{eq:pfe} evaluated at $\zeta_\circ(s)/T$. The weighted average \eqref{eq:overline-Y} accordingly becomes a function $\overline{Y}_\bi(s)$.

As in the analysis of Bilbao and Hamilton\cite{bilbao2018passive}, passivity in discrete time is expressed by the positive-real property of Section \ref{sec:model-system} in terms of the variable $s$: a boundary of the form \eqref{eq:impedance-boundary-condition}, with admittances $Y_{\bi,\bj}(s)$, is \emph{passive} when, for every boundary node $\bi$,
\begin{equation}
\label{eq:passive-admittance}
    \overline{Y}_\bi(s) \textrm{ is analytic and } \Re\left(\overline{Y}_\bi(s)\right)\geq0, \quad\textrm{for all }\sigma_T>0.
\end{equation}
Real admittances $\overline{Y}_\bi\geq0$ are passive, and so is the rigid boundary $\overline{Y}_\bi=0$, for which \eqref{eq:impedance-boundary-condition} reduces to the Neumann condition \eqref{eq:one-sided-neumann}. The frequency-dependent conditions \eqref{eq:fd-impedance-boundary-condition}, \eqref{eq:aux-discrete} are also passive when $a_\bj\geq0$ and the continuous admittance \eqref{eq:pfe} is positive real: $\zeta_\circ(s)/T$ then lies in the open right half-plane for $\sigma_T>0$, so that each $Y_{\bi,\bj}(s)$ in \eqref{eq:Y-discrete} is analytic there with a non-negative real part, and the weights in \eqref{eq:overline-Y} are non-negative.

\subsection{Centered boundary conditions}
\label{sec:centered}
\begin{figure}
    \centering
    \begin{tikzpicture}[x=0.95cm,y=0.95cm,>=stealth,font=\footnotesize]
    \foreach \xs/\wall/\wa/\gv/\pl in {0/2.5/{w_\bj}/{u_\bi}/(a), 4.1/2/{2w_\bj}/{u_{\bi-\bj}}/(b)} {
        \begin{scope}[xshift=\xs cm]
        \fill[black!10] (0.35,-0.75) rectangle (\wall,0.75);
        \draw (0.35,0) -- (2,0);
        \draw[densely dashed] (2,0) -- (3,0);
        \draw[very thick] (\wall,-0.75) -- (\wall,0.75);
        \fill (1,0) circle [radius=1.5pt] (2,0) circle [radius=1.5pt];
        \draw[fill=white] (3,0) circle [radius=1.5pt];
        \node[below left=1pt] at (1,0) {$\bi-\bj$};
        \node[below right=1pt] at (2,0) {$\bi$};
        \draw[->] (1.08,0.1) to[bend left=50] node[above=-1pt] {$\wa$} (1.92,0.1);
        \draw[->] (1.92,-0.1) to[bend left=50] node[below=-1pt] {$w_\bj$} (1.08,-0.1);
        \node[above right=1pt] at (2.55,0.05) {$\tilde{u}_{\bi,\bj}=\gv$};
        \node at (1.9,-1.25) {\pl};
        \end{scope}
    }
    \end{tikzpicture}
    \caption{(a) One-sided and (b) centered Neumann closure of a blocked link $(\bi,\bj)$ at a flat wall. The thick line is the wall position that the closure represents, and the open circle is the ghost value of the link. Each arrow is labelled with the weight by which the value at its tail enters the Laplacian at its head.}
    \label{fig:closures}
\end{figure}
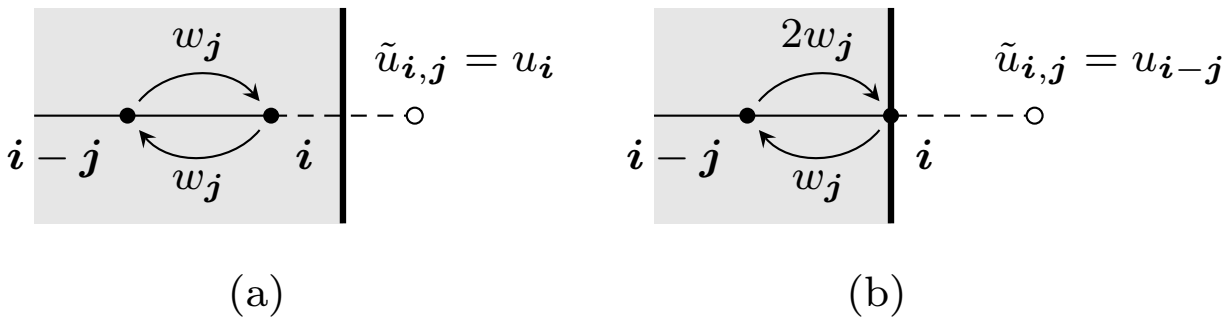

An alternative to the one-sided operators is to base the boundary conditions on the \emph{centered} operator $\mjm\djp=\frac{1}{2}(\djp+\djm)$, with $M_\bj^\pm=\frac{1}{2}(E_\bj^\pm + 1)$.
The centered counterpart of the impedance condition \eqref{eq:impedance-boundary-condition} is
\begin{equation}
\label{eq:centered-impedance}
 -M_\bj^-D_\bj^+ u_\bi^n
 = \frac{A_{\bi,\bj}Y_{\bi,\bj}}{c_0}M_t^-D_t^+u_\bi^n,
 \quad \textrm{when }\qc_{\bi,\bj}=1,
\end{equation}
which corresponds, at a flat wall aligned with the grid, to the formulation of locally reacting surfaces in \cite{kowalczyk2008formulation,kowalczyk2010room}.
The centered operator approximates the derivative in the direction of $\bj$ to second order at the node $\bi$, whereas $\djp$ does so at the midpoint of the link. The centered condition therefore places the wall at the boundary node instead of the midpoint of the blocked link (Fig. \ref{fig:closures}). In the finite-volume interpretation of the SLF scheme, the boundary node at a flat wall accordingly carries a half cell instead of a full cell\cite{hamilton2014finitevolume}.

For $Y_{\bi,\bj}=0$, \eqref{eq:centered-impedance} reduces to the centered Neumann condition $(E_\bj^+-E_\bj^-)u_\bi^n=0$, so that the ghost value is $\tilde{u}_{\bi,\bj}^n=u_{\bi-\bj}^n$. This requires the opposite link $(\bi,-\bj)$ to be open, and the centered closure is therefore defined only for geometries in which no node has blocked links in two opposite directions. Substituting the ghost values in \eqref{eq:stencil}, the centered Neumann closure gives $D_\Delta=D_C$, with
\begin{equation}
\label{eq:centered-laplacian}
    X^2D_Cu_\bi^n = \sumj w_\bj\Big(\q_{\bi,\bj}\left(u_{\bi+\bj}^n-u_\bi^n\right)
    +\qc_{\bi,\bj}\left(u_{\bi-\bj}^n-u_\bi^n\right)\Big).
\end{equation}
A node $\bi$ with a blocked link $(\bi,\bj)$ is thus coupled to the opposite node $\bi-\bj$ with the weight $2w_\bj$, whereas the node $\bi-\bj$ is in general coupled to $\bi$ with the weight $w_\bj$ (Fig. \ref{fig:closures}b). The matrix representation of $D_C$ is therefore in general not symmetric, in contrast to that of $D_N$ (Section \ref{sec:stability-analysis}).
The relation between this loss of symmetry and the instabilities observed with centered closures is examined in Section \ref{sec:example-centered}.

\section{Matrix formulation\label{sec:stability-analysis}}
\subsection{System matrix and stability condition}
Consider solutions of the form
\begin{equation}
\label{eq:ansatz2}
u_\bi^n = \hat{u}_\bi \eu^{sn}.
\end{equation}
In contrast to the plane waves in \eqref{eq:ansatz}, the spatial dependence $\hat{u}_\bi$ is arbitrary.
As in the free-space analysis, the scheme is called stable when no such solution exists with $\sigma_T>0$.

For solutions of this form, the time operators reduce to multiplicative factors as follows:
\begin{equation}
\label{eq:time-operators-laplace}
    D_t^\pm\rightarrow \frac{\eu^{\pm s/2}\zeta_c}{T}, \quad
    M_t^\pm \rightarrow \eu^{\pm s/2}m_c,
    \quad
    D_{tt} \rightarrow \frac{\zeta_c^2}{T^2},
\end{equation}
where $\zeta_c(s)= 2\sinh(s/2)$ and $m_c(s) = \cosh(s/2)$, so that $M_t^\pm D_t^\mp\rightarrow m_c\zeta_c/T$. These functions are related to the bilinear operator of \eqref{eq:aux-transfer} by $\zeta_\circ(s)=\zeta_c(s)/m_c(s)$.

Collecting the amplitudes $\hat{u}_\bi$, $\bi\in\setI$, in a column vector $\vu$, the numerical system \eqref{eq:scheme} can, for solutions of the form \eqref{eq:ansatz2}, be written in matrix form as
\begin{equation}
\label{eq:matrix-equation}
\mK(s)\vu = 0,\quad \mK(s) = \zeta^2_c(s)\mI - 
\lambda^2 \mL,
\end{equation}
where $\mI$ is the $|\setI|\times|\setI|$ identity matrix and $\mL$ is a normalized Laplace matrix, obtained by multiplying the matrix representation of $D_\Delta$ by $X^2$.

The scheme is therefore stable if and only if $\det(\mK(s))\neq0$ for all $\sigma_T>0$, for which it is sufficient that $\vg^*\mK(s)\vg \neq 0$ for all $\sigma_T>0$ and all nonzero complex column vectors $\vg$ of length $|\setI|$.
The components of $\vg$ are denoted by $g_\bi$, $\bi\in\setI$, and its norm by $\|\vg\|^2=\vg^*\vg$.

When $\mL$ in \eqref{eq:matrix-equation} is real symmetric, it has real eigenvalues only, and \eqref{eq:matrix-equation} has a non-trivial solution if and only if $4\sinh^2(s/2) - \lambda^2\phi = 0$ for one of the eigenvalues $\phi$ of $\mL$. This is the free-space characteristic equation \eqref{eq:characteristic} with the gain $L(\bk_X)$ replaced by $\phi$, so that, as in \eqref{eq:gain-bounds}, the system is stable if and only if
\begin{equation}
\label{eq:eigenvalue-condition}
    -\frac{4}{\lambda^2}\leq\phi\leq 0 \quad \textrm{for every eigenvalue $\phi$ of $\mL$.}
\end{equation}

\subsection{Neumann and Dirichlet boundary conditions}
With the Neumann conditions \eqref{eq:one-sided-neumann}, $\mL$ in \eqref{eq:matrix-equation} becomes the matrix representation $\mL_N$ of $X^2D_N$, with the Neumann Laplacian $D_N$ of \eqref{eq:neumann-laplacian}. In terms of the components of a vector $\vg$, this matrix acts as
\begin{equation}
\label{eq:LN-action}
    (\mL_N\vg)_\bi = \sumj w_\bj\,\q_{\bi,\bj}\left(g_{\bi+\bj}-g_\bi\right),
\end{equation}
for $\bi\in\setI$.
The off-diagonal element of $\mL_N$ that couples node $\bi$ to node $\bi+\bp$, with $\bp\in\setR$, is $\q_{\bi,\bp}w_\bp$. Because of \eqref{eq:indicator-assumptions} and $w_\bj=w_{-\bj}$, the matrix is therefore real symmetric.

The analysis of Section \ref{sec:stability-with-boundaries} also uses the Dirichlet matrix $\mL_D$, which represents $X^2D_\Delta$ on the domain $\setI$ with all values outside the domain set to zero:
\begin{equation}
\label{eq:LD-action}
    (\mL_D\vg)_\bi = \sumj w_\bj\left(g_{\bi+\bj}-g_\bi\right),
    \quad g_{\bi+\bj}:=0 \;\;\textrm{when } \bi+\bj\notin\setI.
\end{equation}
This is the Laplace matrix of the scheme with homogeneous Dirichlet conditions on a domain without internal boundaries. Its diagonal elements all equal $-\sumj w_\bj$, as in free space, and the element that couples node $\bi$ to node $\bi+\bp\in\setI$ is $w_\bp$.
Comparing \eqref{eq:LN-action} with \eqref{eq:LD-action}, and using $\q_{\bi,\bj}=0$ when $\bi+\bj\notin\setI$, the Neumann matrix is found as $\mL_N=\mL_D+\mP$, where
\begin{equation}
\label{eq:P-action}
    (\mP\vg)_\bi = \sumj w_\bj\,\qc_{\bi,\bj}\left(g_\bi-g_{\bi+\bj}\right).
\end{equation}
Without internal boundaries, $\mP$ is a diagonal matrix whose element for node $\bi$ is $\sumj w_\bj\qc_{\bi,\bj}$. An internal boundary adds off-diagonal elements, but $\mP$ remains symmetric.

\subsection{Impedance boundary conditions}
The system matrix with the impedance boundary conditions \eqref{eq:impedance-boundary-condition} is found as
\begin{equation}
\label{eq:robin-system-matrix}
    \mK_I(s) = \zeta_c^2(s)\mI - \lambda^2\mL_N + 2\lambda m_c(s)\zeta_c(s)\mB\overline{\mY}(s),
\end{equation}
where $\mB$ and $\overline{\mY}(s)$ are both diagonal matrices, filled with the values of $\beta_\bi$ and $\overline{Y}_\bi(s)$ at the boundary nodes and with zeros elsewhere. For real, frequency-independent admittances, $\overline{\mY}$ is a constant matrix.
For the frequency-dependent conditions of Section \ref{sec:frequency-dependent-boundaries}, the auxiliary variables are determined by $u$ through \eqref{eq:aux-transfer} when $\sigma_T>0$, so that every solution of the form \eqref{eq:ansatz2} with $\sigma_T>0$ satisfies $\mK_I(s)\vu=0$ with $\vu\neq0$.

\section{Stability results\label{sec:stability-with-boundaries}}
By \eqref{eq:eigenvalue-condition}, the scheme with Neumann conditions is stable if and only if the eigenvalues of $\mL_N$ lie in $[-4/\lambda^2,0]$. This section shows that they do whenever the scheme is stable in free space and its coefficients are non-negative. This eigenvalue bound is obtained in two steps: Cauchy's interlacing theorem bounds the Dirichlet matrix of a bounded domain by the Laplace matrix of a periodic domain that contains it (Lemma \ref{lemma:dirichlet}), and Weyl's inequality then bounds the Neumann matrix by the Dirichlet matrix (Lemma \ref{lemma:neumann}). The smallest and largest eigenvalue of a symmetric matrix are denoted by $\phimin$ and $\phimax$.

\begin{lemma}
\label{lemma:dirichlet}
Let the scheme \eqref{eq:scheme}, \eqref{eq:stencil} be stable in free space, and let $\setI\subset\mathbb{Z}^d$ be a bounded domain with arbitrary staircased geometry. Then all eigenvalues of the Dirichlet matrix \eqref{eq:LD-action} lie in $[-4/\lambda^2,0]$.
\end{lemma}

\begin{proof}
Let $W:=\max_{\bj\in\setR}\|\bj\|_\infty$, and choose the minimum vertex $\bO$ and the size $M$ of the periodic domain $\setI_P$ of Section \ref{sec:periodic} such that
\begin{equation}
\label{eq:periodic-domain-condition}
    W \leq i_\nu - O_\nu < M - W,
    \quad \forall\,\bi\in\setI,\;\nu=1,\ldots,d.
\end{equation}
Then $\setI\subset\setI_P$, and two nodes $\bi,\bw\in\setI$ are coupled by the periodic operator if and only if $\bw-\bi\in\setR$, because a coupling across the periodic boundary would require $|w_\nu-i_\nu|\geq M-W$ for some $\nu$. The elements of $\mL_P$ in the rows and columns that belong to the nodes of $\setI$ are therefore those of $\mL_D$. Hence $\mL_D$ is a principal submatrix of $\mL_P$, obtained by removing from $\mL_P$ all rows and columns that correspond to nodes outside $\setI$.

Because $\mL_P$ is real symmetric, one can now apply Cauchy's interlacing theorem\cite{brouwer2012spectraofgraphs}, which states that the eigenvalues of a principal submatrix interlace those of the full matrix. It follows that $\phimin(\mL_D)\geq\phimin(\mL_P)$ and $\phimax(\mL_D)\leq\phimax(\mL_P)$. From Section \ref{sec:periodic}, free-space stability implies $\phimin(\mL_P)\geq-4/\lambda^2$ and $\phimax(\mL_P)\leq0$, and the result follows.
\end{proof}

\begin{lemma}
\label{lemma:neumann}
Let the scheme \eqref{eq:scheme}, \eqref{eq:stencil} be stable in free space with all coefficients $a_\bj\geq0$, and let $\setI\subset\mathbb{Z}^d$ be a bounded domain with arbitrary staircased geometry, possibly including internal boundaries, described by indicators that satisfy \eqref{eq:indicator-assumptions}. Then all eigenvalues of the Neumann matrix \eqref{eq:LN-action} lie in $[-4/\lambda^2,0]$.
\end{lemma}

\begin{proof}
The Neumann matrix is the sum $\mL_N=\mL_D+\mP$ of the Dirichlet matrix and the real symmetric matrix $\mP$ of \eqref{eq:P-action}. When $a_\bj\geq0$, each diagonal element of $\mP$ is non-negative and at least as large as the sum of the absolute values of the other elements in its row, so that $\mP$ is positive semi-definite by Gershgorin's circle theorem\cite{brouwer2012spectraofgraphs}. By Weyl's inequality for the eigenvalues of a sum of symmetric matrices\cite{brouwer2012spectraofgraphs},
\begin{equation}
    \phimin(\mL_N)\geq\phimin(\mL_D)+\phimin(\mP)\geq\phimin(\mL_D)\geq-\frac{4}{\lambda^2},
\end{equation}
where the last step follows from Lemma \ref{lemma:dirichlet}.
For the upper bound, the off-diagonal elements of $\mL_N$ are non-negative and each of its rows sums to zero, so that $\phimax(\mL_N)\leq0$, again by Gershgorin's circle theorem.
\end{proof}

For a scheme with non-negative coefficients and rigid walls, the stability condition \eqref{eq:eigenvalue-condition} is equivalent to $\lambda\leq\lambda_\textrm{num}$, with
\begin{equation}
\label{eq:lambda-num}
    \lambda_\textrm{num} := \frac{2}{\sqrt{-\phimin(\mL_N)}},
\end{equation}
which depends on the geometry. Lemma \ref{lemma:neumann} states that $\lambda_\textrm{num}\geq\lambda_\textrm{max}$ for every domain.

\begin{remark*}
In these eigenvalue bounds, the non-negativity of the coefficients is used only in Lemma \ref{lemma:neumann}: blocking a link adds a positive semi-definite term to the Laplace matrix, so that a boundary can only raise its eigenvalues. With a negative coefficient, the corresponding term is negative semi-definite and the lower bound no longer follows. For non-negative coefficients, $-\mL_N$ is the Laplace matrix of a weighted graph obtained from the periodic grid by removing nodes and links, and Lemma \ref{lemma:neumann} is the weighted counterpart of the known result that removing edges or vertices does not increase the Laplace eigenvalues of a graph~\cite[Prop.~3.2.1]{brouwer2012spectraofgraphs}. Lemma \ref{lemma:dirichlet}, in contrast, requires no sign condition. With the stability condition \eqref{eq:eigenvalue-condition}, it shows that every scheme that is stable in free space is also stable with homogeneous Dirichlet conditions on a domain without internal boundaries.
\end{remark*}

The following theorem adapts the frequency-domain argument of Bilbao and Hamilton~\cite{bilbao2018passive} for FV schemes. The bound on the Neumann term, which they obtain from a computed eigenvalue, is supplied here by Lemma \ref{lemma:neumann}.

\begin{theorem}
\label{theorem:impedance}
Let the scheme \eqref{eq:scheme}, \eqref{eq:stencil} be stable in free space with all coefficients $a_\bj\geq0$, and let $\setI\subset\mathbb{Z}^d$ be a bounded domain with arbitrary staircased geometry, possibly including internal boundaries, described by indicators that satisfy \eqref{eq:indicator-assumptions}. Then the scheme is stable with the one-sided impedance boundary conditions \eqref{eq:impedance-boundary-condition} for any passive boundary admittance in the sense of \eqref{eq:passive-admittance}.
\end{theorem}

\begin{proof}
For contradiction, assume that a solution of the form \eqref{eq:ansatz2} exists with $\overline{s}=\overline\sigma_T+\iu\overline\omega_T$ and $\overline\sigma_T>0$. Then $\mK_I(\overline{s})\vg=0$ for some $\vg\neq0$, with $\mK_I$ given in \eqref{eq:robin-system-matrix}, and therefore
\begin{equation}
\label{eq:theorem-impedance-1}
    \vg^*\mK_I(\overline{s})\vg =
    \ozeta^2_c\|\vg\|^2 - \lambda^2\vg^*\mL_N\vg + 2\lambda\om_c\ozeta_c\,\vg^*\mB\overline{\mY}(\overline{s})\vg = 0,
\end{equation}
with the shorthands $\ozeta_c=\zeta_c(\overline{s})$ and $\om_c=m_c(\overline{s})$. Since the Rayleigh quotient of a symmetric matrix lies between its smallest and largest eigenvalues\cite{brouwer2012spectraofgraphs}, Lemma \ref{lemma:neumann} implies that the number $\theta:=-(\lambda^2/4)\,\vg^*\mL_N\vg/\|\vg\|^2$ satisfies $0\leq\theta\leq1$.
Since $\om_c\ozeta_c=\sinh(\overline{s})$ has no roots off the imaginary axis, \eqref{eq:theorem-impedance-1} may be divided by $\om_c\ozeta_c$. Using $\ozeta_c^2/(\om_c\ozeta_c)=2\tanh(\overline{s}/2)$ and $4/(\om_c\ozeta_c)=2\coth(\overline{s}/2)-2\tanh(\overline{s}/2)$, this gives
\begin{equation}
\label{eq:theorem-impedance-2}
    \|\vg\|^2\Big((1-\theta)\,2\tanh(\overline{s}/2)+\theta\,2\coth(\overline{s}/2)\Big)
    +2\lambda\,\vg^*\mB\overline{\mY}(\overline{s})\vg=0.
\end{equation}
Both hyperbolic functions have a strictly positive real part when $\overline\sigma_T>0$,
\begin{align}
    \Re\left(\tanh(\overline{s}/2)\right)&=\frac{\sinh(\overline\sigma_T)}{\cosh(\overline\sigma_T)+\cos(\overline\omega_T)}>0,\\
    \Re\left(\coth(\overline{s}/2)\right)&=\frac{\sinh(\overline\sigma_T)}{\cosh(\overline\sigma_T)-\cos(\overline\omega_T)}>0,
\end{align}
so that the real part of the first term in \eqref{eq:theorem-impedance-2} is strictly positive for every $\theta\in[0,1]$.
For the second term, $\vg^*\mB\overline{\mY}(\overline{s})\vg=\sum_{\bi\in\setI}\beta_\bi\overline{Y}_\bi(\overline{s})|g_\bi|^2$, where $\beta_\bi\geq0$ because $a_\bj\geq0$, and $\Re(\overline{Y}_\bi(\overline{s}))\geq0$ by \eqref{eq:passive-admittance}. Its real part is therefore non-negative.
The real part of the left-hand side of \eqref{eq:theorem-impedance-2} is thus strictly positive, which is a contradiction. Hence no solution with $\overline\sigma_T>0$ exists and the system is stable.
\end{proof}

\section{Examples\label{sec:examples}}

\begin{figure}
    \centering
    \includegraphics{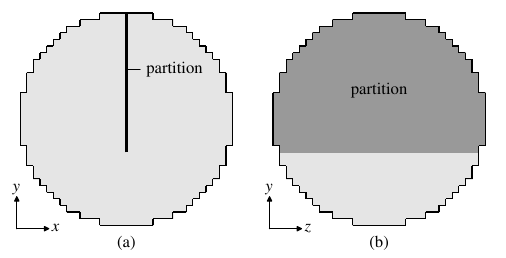}
    \caption{Cross-sections of the staircased sphere with partition for $N=32$, (a) normal to the partition and (b) in its plane.}
    \label{fig:sphere}
\end{figure}

\subsection{Stability limit on a staircased domain}
\label{sec:example-limit}
Table \ref{tab:limits} lists the limit $\lambda_\textrm{num}$ of \eqref{eq:lambda-num} for the seven compact schemes tabulated in \cite{kowalczyk2010room}, computed on a staircased sphere with a diameter of $N$ grid steps that contains a thin partition (Fig. \ref{fig:sphere}). The CCP and OCTA stencils couple only one half and one quarter of the nodes of the cubic grid, and a single sub-grid is used for these schemes. These are the FCC and the body-centered cubic (BCC) grids, respectively.

In all 21 cases $\lambda_\textrm{num}>\lambda_\textrm{max}$, and the difference decreases as the grid is refined\cite{hamilton2016phd}. The free-space limit therefore leaves no significant margin on domains of practical size.
The table also lists the bound $\lambda_E$ of the energy analysis\cite{smits2025optimised}, which for these schemes equals $(2/\sumj w_\bj)^{1/2}$. It coincides with $\lambda_\textrm{max}$ for the SLF and OCTA schemes, and lies between 18\% and 24\% below it for the other five schemes.

\begin{table}
    \centering
    \caption{Stability limits of the compact schemes of \cite{kowalczyk2010room}: energy bound $\lambda_E$, free-space limit $\lambda_\textrm{max}$, and limit $\lambda_\textrm{num}$ of the sphere with partition for three diameters $N$. Decimal values are rounded down to four places.}
    \label{tab:limits}
    \begin{tabular}{lcccccc}
    \hline
     & & \multicolumn{2}{c}{$\lambda_\textrm{max}$} & \multicolumn{3}{c}{$\lambda_\textrm{num}$} \\
    Scheme & $\lambda_E$ & Exact & Decimal & $N=16$ & $N=32$ & $N=64$ \\
    \hline
    SLF & 0.5773 & $1/\sqrt{3}$ & 0.5773 & 0.5846 & 0.5791 & 0.5777 \\
    OCTA (BCC) & 1.0000 & 1 & 1.0000 & 1.0379 & 1.0094 & 1.0023 \\
    CCP (FCC) & 0.8164 & 1 & 1.0000 & 1.0061 & 1.0013 & 1.0003 \\
    IDWM & 0.7152 & -- & 0.8908 & 0.8936 & 0.8914 & 0.8910 \\
    IISO & 0.7071 & $\sqrt{3}/2$ & 0.8660 & 0.8751 & 0.8681 & 0.8665 \\
    IISO2 & 0.6928 & $\sqrt{3}/2$ & 0.8660 & 0.8663 & 0.8660 & 0.8660 \\
    IWB & 0.7559 & 1 & 1.0000 & 1.0000 & 1.0000 & 1.0000 \\
    \hline
    \end{tabular}
\end{table}

\subsection{Simulations at the free-space limit}
\label{sec:example-time-domain}
\begin{figure}
    \centering
    \includegraphics[width=\textwidth]{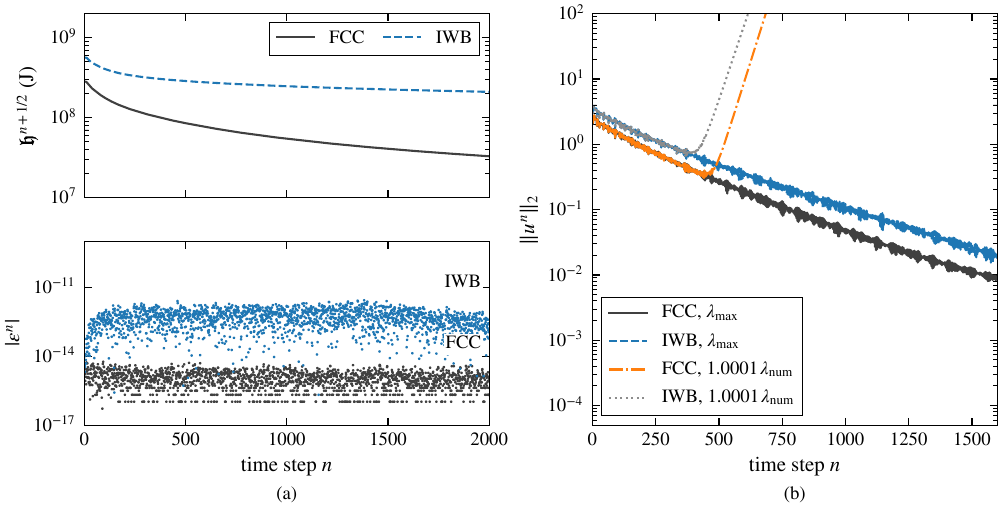}
    \caption{Simulations with the FCC and IWB schemes on the sphere with partition, $N=32$. (a) Numerical energy \eqref{eq:energy} at $\lambda=\lambda_\textrm{max}$ with frequency-independent walls (top), and error $\varepsilon^n$ of the balance \eqref{eq:energy-balance} (bottom). (b) Euclidean norm of the grid function with frequency-dependent walls, at the free-space limit $\lambda_\textrm{max}$ and at 0.01\% above the limit $\lambda_\textrm{num}$ of the domain.}
    \label{fig:time-domain}
\end{figure}

Fig. \ref{fig:time-domain} shows simulations with the FCC and IWB schemes on the sphere with $N=32$. Both schemes have $\lambda_\textrm{max}=1$.
In panel (a), all walls have the frequency-independent admittance $Y_{\bi,\bj}=0.05$, the schemes are run at $\lambda=\lambda_\textrm{max}$, and the field is excited by a Kronecker impulse at a single node in the first time step. The solution is monitored with the energy-like quantity of \cite{smits2025optimised}, referred to here as the numerical energy. With $u$ interpreted as a velocity potential, it is given by
\begin{equation}
\label{eq:energy}
    \mathfrak{h}^{n+1/2} = \frac{\rho_0V}{2}\left(\frac{\|D_t^+\vu^n\|^2}{c_0^2} - \frac{(\vu^{n+1})^\mathsf{T}\mL_N\vu^n}{X^2}\right),
\end{equation}
where $\vu^n$ is the vector of nodal values at time step $n$, $\rho_0$ is the density of the medium and $V$ is the cell volume per node. After the first time step there is no source, and the numerical energy satisfies the balance\cite{smits2025optimised}
\begin{equation}
\label{eq:energy-balance}
    D_t^+\mathfrak{h}^{n-1/2} = -\mathfrak{b}^n, \qquad
    \mathfrak{b}^n = \frac{2\rho_0V}{c_0X}\sum_{\bi}\beta_\bi\overline{Y}_\bi\left(M_t^-D_t^+u_\bi^n\right)^2,
\end{equation}
where $\mathfrak{b}^n$ is the boundary loss and the sum runs over the boundary nodes. The boundary loss is non-negative when $\beta_\bi\overline{Y}_\bi\geq0$. In both simulations $\mathfrak{h}$ remains positive and decays, with no increase beyond rounding errors. The balance \eqref{eq:energy-balance} is satisfied at every time step to the same precision, so that the decay is accounted for entirely by the losses at the walls. The error $\varepsilon^n$ in Fig. \ref{fig:time-domain}a is the difference between the two sides of \eqref{eq:energy-balance} over one time step, relative to the value of $\mathfrak{h}$ after the first time step. The plot shows that energy is preserved to within numerical errors.

In panel (b), the walls have a frequency-dependent admittance of the form \eqref{eq:pfe}, with $\gamma_\infty=0.01$ and five poles, $\eta_p=-0.05$, $-0.05\pm0.397\iu$ and $-0.075\pm1.498\iu$, with the residues $r_p=0.0025$, $0.025\pm0.0032\iu$ and $0.0225\pm0.0011\iu$, all in units of $c_0/X$. This admittance is positive real, and its real part varies between 0.01 and 0.51 along the frequency axis. The initial state $u^0=u^1$ is a smooth pulse: a Gaussian with a standard deviation of $2.4X$, tapered to zero at a distance of $7.1X$ from its center. It is placed between the wall and the partition, so that it vanishes at all boundary nodes, as assumed in Section \ref{sec:model-system}.
At $\lambda=\lambda_\textrm{max}$ the amplitude decays for both schemes. It falls below 1\% of its initial value within 1200 time steps, and no growth is observed over $10^6$ steps.
The other two curves are obtained at $\lambda=1.0001\,\lambda_\textrm{num}$, where $\lambda_\textrm{num}$ is the limit \eqref{eq:lambda-num} for this domain (Table \ref{tab:limits}). This excess of 0.01\% is sufficient to make both schemes unstable.

\subsection{Centered closure at a re-entrant corner}
\label{sec:example-centered}
\begin{figure}
    \centering
    \includegraphics[width=\textwidth]{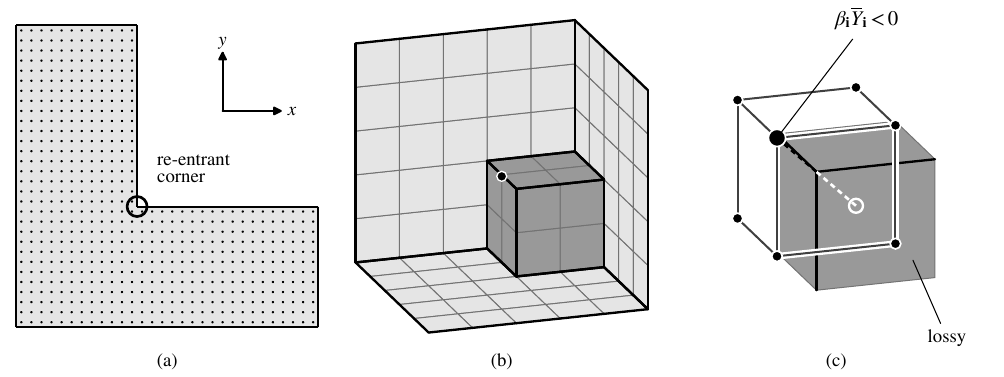}
    \caption{Domains of Sections \ref{sec:example-centered} and \ref{sec:example-negative}. (a) L-shaped domain with its nodes. (b) Cube of $5^3$ nodes with a block of $2^3$ nodes removed at one corner, seen from inside the domain. The walls of the block (dark) are lossy. (c) Corner of the block in the view of (b), with the seven nodes next to it. The large filled circle is the node with $\beta_\bi\overline{Y}_\bi<0$, which is also marked in (b). The dashed line is its blocked diagonal link, which ends at the removed node inside the block (open circle).}
    \label{fig:rectangular}
\end{figure}

Let $\mL_C$ denote the matrix representation of $X^2D_C$, with the centered Neumann Laplacian $D_C$ of \eqref{eq:centered-laplacian}. As in Section \ref{sec:stability-analysis}, but without requiring symmetry, the system \eqref{eq:matrix-equation} with $\mL=\mL_C$ has a non-trivial solution if and only if $4\sinh^2(s/2)=\lambda^2\mu$ for an eigenvalue $\mu$ of $\mL_C$, that is, $\eu^s+\eu^{-s}=2+\lambda^2\mu$. This matrix is not symmetric, and when $\mu$ is not real, neither of the two roots $\eu^{\pm s}$ lies on the unit circle. Because the roots are reciprocal, one of them has $\sigma_T>0$, for every $\lambda>0$. A non-real eigenvalue of $\mL_C$ therefore makes the scheme unstable at every Courant number, and the instability cannot be removed by reducing the time step~\cite{hamilton2016phd}.

\begin{figure}
    \centering
    \includegraphics[width=\textwidth]{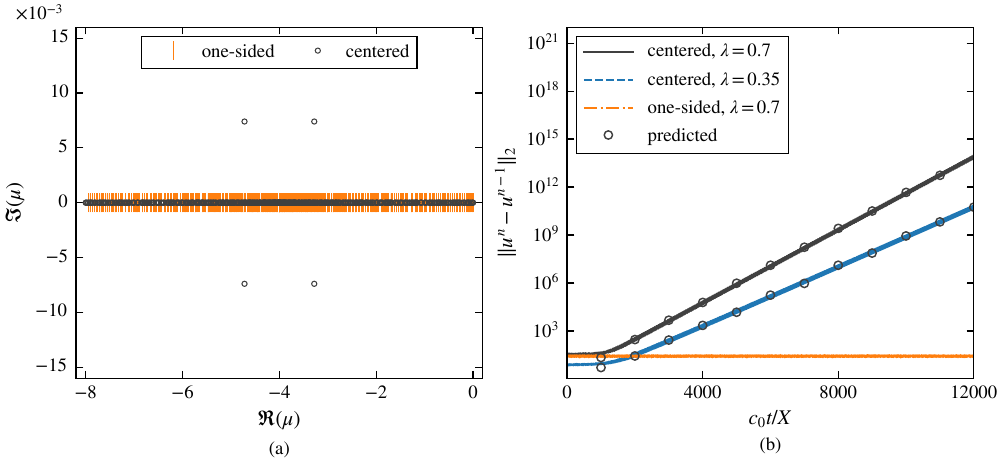}
    \caption{Five-point scheme with rigid walls on the L-shaped domain of Fig. \ref{fig:rectangular}a. (a) Eigenvalues $\mu$ of the Laplace matrix with the one-sided closure ($\mL_N$) and with the centered closure ($\mL_C$). Note the scale of the imaginary axis. (b) Norm of the time difference of the solution for both closures. The circles show the growth predicted from the non-real eigenvalues of $\mL_C$.}
    \label{fig:centered}
\end{figure}

Fig. \ref{fig:centered} shows an example for the five-point scheme in two dimensions, for which $\lambda_\textrm{max}=1/\sqrt{2}$, with rigid walls on the L-shaped domain of Fig. \ref{fig:rectangular}a. The domain consists of a square of $30\times30$ nodes without a corner block of $18\times18$ nodes, so that both arms are 12 nodes wide. The matrix $\mL_C$ has two complex-conjugate pairs of eigenvalues with $\Im(\mu)=\pm7.4\times10^{-3}$, whereas the eigenvalues of $\mL_N$ are real and lie in $[-8,0]$. Started from random nodal values, $u^0=u^1$, the scheme with centered closure is unstable at both $\lambda=0.7$ and $\lambda=0.35$, and grows as predicted from the non-real eigenvalues. With the one-sided closure the solution remains bounded.

The instability is not particular to this shape. All 66 L-shaped domains with arm widths between 10 and 20 nodes within the same square have non-real eigenvalues, whereas all eigenvalues are real for the full square.
For the five-point scheme on a rectangular domain, $\mL_C$ is similar to a symmetric matrix through a diagonal scaling, and the scheme with centered closure is stable up to $\lambda_\textrm{max}$, but a re-entrant corner breaks this symmetry~\cite{hamilton2016phd}.

\subsection{Negative coefficients}
\label{sec:example-negative}
In addition to the schemes of Table \ref{tab:limits}, Kowalczyk and van Walstijn\cite{kowalczyk2010room} named a third interpolated isotropic scheme, IISO3, which they did not tabulate. Its link weights are $w_\bj=1/12$, $7/24$ and $-1/16$ for the links with $\|\bj\|^2=1$, 2 and 3. The scheme is stable in free space up to $\lambda_\textrm{max}=\sqrt{3}/2$, as are the IISO and IISO2 schemes, but the coefficients of its eight diagonal links are negative.

\begin{figure}
    \centering
    \includegraphics{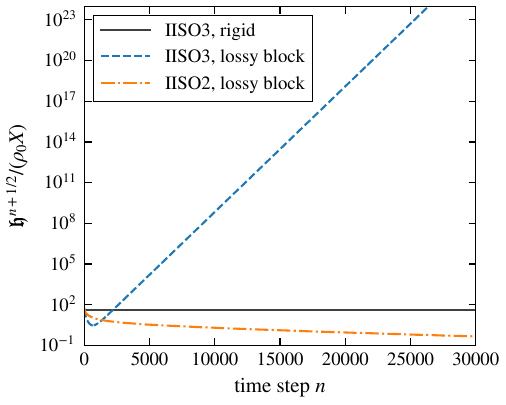}
    \caption{Normalized numerical energy $\mathfrak{h}^{n+1/2}/(\rho_0X)$ for the IISO3 and IISO2 schemes at $\lambda=\sqrt{3}/2$ on the cube with a removed block (Fig. \ref{fig:rectangular}b), with rigid walls and with the admittance $Y_{\bi,\bj}=1$ on the walls of the block.}
    \label{fig:negative}
\end{figure}

Fig. \ref{fig:negative} shows the numerical energy \eqref{eq:energy} for simulations at $\lambda=\sqrt{3}/2$ on a cube of $5^3$ nodes from which a block of $2^3$ nodes is removed at one corner (Fig. \ref{fig:rectangular}b), started from random nodal values, $u^0=u^1$. With rigid walls the IISO3 scheme is still stable on this domain, where the eigenvalues of $\mL_N$ remain within $[-4/\lambda^2,0]$, and the energy is conserved. When the walls of the removed block are given the real admittance $Y_{\bi,\bj}=1$, the node that faces the inner corner of the block has a diagonal link as its only blocked link (Fig. \ref{fig:rectangular}c). This link meets the three faces of the block at their common corner, and the normal of each face gives the same factor $A_{\bi,\bj}=1/\sqrt{3}$, so that $\beta_\bi\overline{Y}_\bi=-1/32$. The boundary update then supplies energy at this node instead of absorbing it, although the wall admittance itself is passive, and the solution grows exponentially. With the IISO2 scheme, which has non-negative coefficients, the energy decays monotonically for the same walls.
This difference corresponds to the condition $\beta_\bi\geq0$ in the proof of Theorem \ref{theorem:impedance}.

\section{Summary and concluding remarks\label{sec:summary}}
A proof was provided that leapfrog FDTD schemes with non-negative stencil coefficients and one-sided boundary closures are stable up to the free-space limit on staircased domains of arbitrary shape, including domains with internal boundaries. The result holds for rigid walls and for passive impedance walls, including frequency-dependent admittances integrated with the trapezoidal rule.

The time step can therefore be chosen from the free-space analysis alone, without computing eigenvalues. This matters most for the FCC scheme and the compact interpolated schemes, which are used for their low dispersion error and for which earlier proofs gave a lower limit. It confirms that these schemes can be run at the Courant number for which their dispersion was analyzed in free space, thereby avoiding the increase in dispersion error that is typically caused by reducing the time step.

Numerical examples were given to illustrate the result and the role of its two assumptions. The known instability of the centered closure was reproduced on an L-shaped domain, where the Laplace matrix has non-real eigenvalues and reducing the time step cannot restore stability. With a negative coefficient, the boundary update can supply energy to the field even when the wall admittance is passive and the scheme is stable with rigid walls on the same domain. Stencils of formal high order have negative coefficients and are therefore not guaranteed to be stable with the one-sided closures considered.

In follow-up work, the analysis will be extended to implicit finite-difference schemes and to schemes for dissipative media.

\section*{Acknowledgments}
A generative AI tool (Claude, Anthropic) was used for language editing, checking derivations and code assistance. The author takes full responsibility for the content.

\printbibliography

\end{document}